\documentclass[sigconf]{acmart}
\setcopyright{none}
\renewcommand\footnotetextcopyrightpermission[1]{}

\usepackage{array}
\usepackage{algorithm}
\usepackage[noend]{algpseudocode}
\algrenewcommand\algorithmicrequire{\textbf{Input:}}
\algrenewcommand\algorithmicensure{\textbf{Output:}}
\algnewcommand\algorithmicstate{\textbf{State:}}
\algnewcommand\AlgState{\item[\algorithmicstate]}
\usepackage{pifont}

\newcounter{takeaway}
\newenvironment{takeaway}{%
  \refstepcounter{takeaway}%
  \begin{center}\begin{tabular}{@{}p{0.97\columnwidth}@{}}\toprule
  \textbf{Takeaway.}~\itshape}{%
  \\\bottomrule\end{tabular}\end{center}}

\newcommand{\stepno}[1]{\ding{\numexpr201+#1\relax}}
\newcommand{\supplink}{\url{https://github.com/Dreamer-HIT/SALT}}

\begin{document}

\title{SALT: Fail-Fast Session Admission for Prefix-Cached LLM Serving under Overload}

\author{Jie Dai}
\affiliation{\institution{Harbin Institute of Technology}\country{China}}
\email{daijiehit@foxmail.com}
\author{Meng Hao}
\affiliation{\institution{Harbin Institute of Technology}\country{China}}
\email{haomeng@hit.edu.cn}
\author{Weizhe Zhang}
\affiliation{\institution{Harbin Institute of Technology}\country{China}}
\email{wzzhang@hit.edu.cn}
\author{Jiaxi Li}
\affiliation{\institution{Harbin Institute of Technology}\country{China}}
\email{lijiaxi040601@163.com}
\author{Hongwei Yang}
\affiliation{\institution{Harbin Institute of Technology}\country{China}}
\email{yanghongwei@hit.edu.cn}
\author{Hui He}
\affiliation{\institution{Harbin Institute of Technology}\country{China}}
\email{hehui@hit.edu.cn}
\author{Desheng Wang}
\affiliation{\institution{Harbin Institute of Technology, Shenzhen}\country{China}}
\email{wangdesheng@hit.edu.cn}
\renewcommand{\shortauthors}{Dai et al.}
\begin{abstract}
Supercomputing centers and GPU clusters now operate LLM inference services for thousands of users, and agentic
applications send them long, multi-turn sessions.
Prefix caching makes these sessions cheap but forces a node's GPU memory to hold both the running requests and the
cache that accelerates them.
This coupling makes a serving node metastable: a short overload can collapse vLLM, leaving cache hits and goodput at
zero long after the load subsides.
Capping the active sessions prevents the collapse, but existing session-level controllers park the sessions they
cannot admit.
We show in a queueing model that parking turns a transient overload into a lasting backlog, whereas rejecting excess
sessions at their first request confines its after-effect to the sessions already admitted.
We present SALT (Session Admission via Life Tables), a session-level admission control scheme for unmodified vLLM
that decides once per session, at its first request, and never rejects a turn of an admitted session.
SALT sizes its session window without tuning: it budgets each session at its lifetime-average KV-cache footprint,
learned online in a life table, plus a Gaussian margin.
In 23 overload runs, SALT never collapses, whereas vLLM's default scheduler collapses in 22.
SALT improves goodput after an overload by 6.7$\times$ over vLLM's default scheduler and by 33\% over Mooncake-style
request rejection.
Compared with the parking of CONCUR and Basin, it starts 2.5--3.4$\times$ as many sessions within the first-token latency objective.
\end{abstract}

\ccsdesc[500]{Computer systems organization~Cloud computing}
\ccsdesc[500]{Software and its engineering~Scheduling}
\ccsdesc[300]{Software and its engineering~Memory management}
\ccsdesc[300]{Mathematics of computing~Queueing theory}
\ccsdesc[100]{General and reference~Performance}

\keywords{LLM serving, prefix caching, admission control, metastable failures, GPU memory management}

\maketitle
\pagestyle{plain}

\section{Introduction}
\label{sec:intro}

Supercomputing centers now run LLM inference as a service on their GPU nodes: a serving platform on the Alps
supercomputer at CSCS has served 13 million requests from over 1000 researchers~\cite{opentela}, ALCF serves models
with vLLM on DGX A100 nodes~\cite{first}, and GWDG's Slurm-native service has served over 100,000 users~\cite{saia}.
These services are interactive and bursty, whereas HPC clusters are built for batch jobs~\cite{opentela,saia}.

Multi-turn chat and agentic applications send each session's growing context back to the model on every turn.
In a one-day sample (\S\ref{sec:eval:setup}) of the public GitHub Copilot agent traces~\cite{ghcp}, a session makes 27
model calls on average and ends with a context of 77K tokens.
Prefix caching lets the engine reuse the KV cache of this context, the attention keys and values it has already
computed, instead of recomputing it~\cite{vllm,sglang}.

Prefix caching couples the requests the engine is running with the cache that makes them cheap.
Both live in one pool of GPU memory: every running request needs KV blocks, and every cached prefix holds blocks that
a later turn of its session may reuse.
We measure an engine by its \emph{goodput}, the turns per second that meet a time to first token (TTFT) of at most
3\,s and a time per output token of at most 100\,ms. A user first notices the TTFT of a session's first request,
including any wait before admission.

\begin{figure}[t]
\centering
\includegraphics[width=\columnwidth]{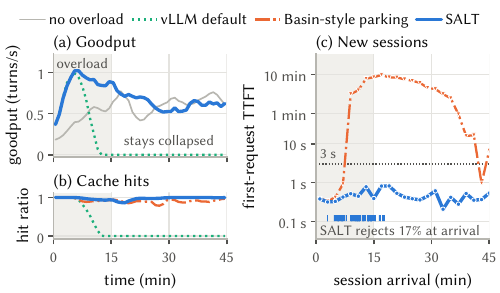}
\Description{Three panels over a 45-minute run that starts with a 15-minute overload: the goodput of vLLM's default scheduler and SALT, and the prefix-cache hit ratio and the first-request latency of new sessions for vLLM's default scheduler, Basin-style parking and SALT.}
\caption{After a 15-minute overload (shaded), vLLM's default scheduler stays collapsed and Basin-style parking makes new
sessions wait minutes, while SALT starts the sessions it admits in about a second (A800, Llama-3.1-8B, Synth; three
seeds; (a)~3-minute mean; (c)~median by arrival, waiting sessions included; ticks: rejected arrivals).}
\label{fig:timeline}
\end{figure}

\textbf{A collapse that outlives the overload.}
In Figure~\ref{fig:timeline}, a 15-minute overload hits vLLM~\cite{vllm}, and then the arrival rate returns to a
level the engine sustains when there is no overload (gray).
During the overload the default scheduler loses its cache hits (Figure~\ref{fig:timeline}b) and its goodput falls to
zero (Figure~\ref{fig:timeline}a), and it stays there \textbf{even after the load subsides}.
On our synthetic agent workload, Synth, vLLM collapses in 8 of 10 overload runs and in none of 3 runs without the
overload (\S\ref{sec:motivation:collapse}). A host-memory KV tier does not prevent the collapse.
The engine is metastable: a sustaining effect keeps it in a bad state ``even after the trigger is
removed''~\cite{huang2022}.

\textbf{Two feedback loops.}
Running requests evict cached prefixes. Returning turns then miss, recompute their context and run longer, which
keeps more requests running (loop R1 in Figure~\ref{fig:loops}). Queueing also lengthens the time between a session's turns, and even more contexts are
evicted before they are reused (loop R2).
Concurrent work reports a similar cache-driven collapse on prefill--decode disaggregated SGLang~\cite{basin}.

\textbf{Session caps.}
Rejecting individual requests, as queue caps do and as Mooncake does when a request's predicted latency would miss its
objective~\cite{mooncake}, works at the wrong granularity. Most rejected turns belong to sessions already being served,
and each rejection wastes the context its session has cached.
Capping the active sessions is the right granularity and prevents the collapse.
CONCUR~\cite{concur} keeps the agents it cannot admit pending, and Basin~\cite{basin} parks the first calls of new
sessions at its gateway. We call both \emph{parking}: a session waits at the gateway until a slot frees.
CONCUR targets offline batch inference, where the batch's completion time is what counts. Basin sheds parked sessions
only under sustained overload, once the head of its queue has waited 15 minutes.

These controllers have two shortcomings.
First, parking does not remove the overload but moves it to the gateway as a \emph{post-overload backlog}.
Under Basin-style parking, sessions that arrive after the overload wait minutes for their first token
(Figure~\ref{fig:timeline}c).
Second, the cap must fit the workload. CONCUR's published thresholds cost goodput on our workload, and thresholds tuned on one
workload thrash the cache when contexts double (\S\ref{sec:eval:window}).

\textbf{Our insight: fail-fast admission at the session boundary.}
We observe that what a session cap does with the sessions it cannot admit determines how long the effects of an
overload last.
In a session-level queueing model (\S\ref{sec:analysis}), parking leaves a backlog whose drain time grows without
bound as the post-overload load approaches capacity.
Rejecting excess sessions at their first request (\emph{fail-fast}) confines the after-effect to the remaining
lifetimes of admitted sessions and loses no throughput at saturation (\S\ref{sec:analysis:greedy}).
Telephone networks likewise block a new call at setup rather than drop calls in progress.
A session parked for minutes misses its latency objective anyway, whereas a rejected client can try another node at
once.

\textbf{We present SALT} (Session Admission via Life Tables), a session-level admission control scheme that
implements this principle as a gateway in front of an unmodified vLLM engine.
Failing fast leaves no post-overload backlog, which addresses the first shortcoming.
The core of SALT is its session window, the number of sessions it lets be active at once. Sizing it needs no tuning
step, which addresses the second.
Because an admission is never taken back, the window must be right from the start, so SALT budgets each session at
its lifetime-average KV footprint, learned online in a life table of how sessions grow over their lifetimes.
A Gaussian margin absorbs fluctuations, and an idle weighting charges an idle session by its chance of returning soon.
We make the following contributions:
\begin{itemize}
  \item \textbf{Fail-fast session admission:} In a queueing model, we show that fail-fast admission bounds the
        after-effect of an overload, which parking cannot, and rejects the fewest sessions among rules that never
        make a session wait (\S\ref{sec:analysis}).
  \item \textbf{A window without a tuning step:} We show that the window must budget lifetime-average rather than
        current footprints, and we relate it to a time-to-live (TTL) budget for the prefix cache (\S\ref{sec:design}).
  \item \textbf{GPU evaluation:} In 23 overload runs on one and four GPUs, SALT never collapses, whereas vLLM's
        default scheduler collapses in 22. After the overload, its goodput is 6.7$\times$ the default scheduler's,
        and on Synth it starts 2.5--3.4$\times$ as many sessions on time as parking (\S\ref{sec:eval}).
\end{itemize}

Our code will be released at \supplink.

\section{Background and Motivation}
\label{sec:motivation}

\subsection{Prefix Caching for Multi-Turn Sessions}
\label{sec:motivation:cache}

A session is a sequence of turns. Turn $k$ sends the whole context so far plus some new input, and the engine
generates the output.
With prefix caching, vLLM keeps the KV blocks of a finished request in its pool and reuses them when a later request
starts with the same tokens~\cite{vllm}.
Freed blocks stay cached until the pool needs space, and vLLM then evicts the least recently released blocks first.
A returning turn whose context is still cached skips most of its prefill, the forward pass over the prompt. A turn
whose context was evicted must recompute it.
On Alps, for a reasoning model, over 90\% of the input repeats recent requests~\cite{opentela}.
Running requests and cached prefixes share one pool of $M$ tokens (about 462K tokens for Llama-3.1-8B on our A800).

\subsection{Cache-Induced Metastability}
\label{sec:motivation:collapse}

\begin{figure}[t]
\centering
\includegraphics[width=\columnwidth]{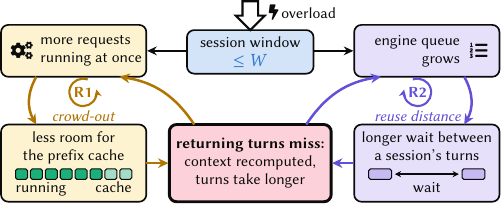}
\Description{Causal-loop diagram with two reinforcing loops that share the node where returning turns miss the prefix cache; a session window bounds the two nodes where the overload enters.}
\caption{Two feedback loops keep the engine collapsed after the overload, and a session window (blue) bounds both places
where the overload enters.}
\label{fig:loops}
\end{figure}

\textbf{A 15-minute overload leaves vLLM collapsed.}
We overloaded vLLM with Synth, the synthetic agent workload of \S\ref{sec:eval:setup}, for 15 minutes and then ran it for
30 minutes at a rate it sustains. A control run saw only the lower rate, with the same seed.
We call a run \emph{collapsed} if the engine is still stuck in its last 10 minutes: a hit ratio below 0.3 and more
than five requests waiting in the engine queue on average.
vLLM's default scheduler collapsed in 8 of 10 overload runs of Synth, the eight paired runs of Figure~\ref{fig:main}a and
two pilot runs, and in none of the 3 controls.
In the collapsed state the hit ratio was zero, and goodput was still zero 20--30 minutes after the overload.
Preemptions were rare, but running requests held 96\nobreakdash--98\% of the KV pool and left the cache no room.
A host-memory KV tier as large as the GPU pool did not help, because a second tier keeps evicted prefixes but
does not bound the memory of the requests that are running.
Figure~\ref{fig:loops} shows the two feedback loops that keep the engine there.

\subsection{Limitations of Existing Remedies}
\label{sec:motivation:remedies}

Table~\ref{tab:remedies} compares the existing remedies with SALT.

\begin{table}[t]
\centering
\caption{What each remedy does with the load it cannot serve, and what that costs on Synth (\S\ref{sec:eval}).}
\label{tab:remedies}
\footnotesize
\setlength{\tabcolsep}{2.5pt}
\begin{tabular}{@{}>{\raggedright\arraybackslash}p{0.27\columnwidth}>{\raggedright\arraybackslash}p{0.24\columnwidth}%
>{\raggedright\arraybackslash}p{0.21\columnwidth}>{\raggedright\arraybackslash}p{0.215\columnwidth}@{}}
\toprule
Remedy & Excess load goes to & Must be chosen & Cost \\
\midrule
vLLM default; host KV tier; running-request limit & engine queue & tier size; limit & collapse persists \\
Queue cap; predicted-TTFT rejection~\cite{mooncake} & rejected turns & cap; latency model & breaks sessions \\
CONCUR~\cite{concur} & pending at the gateway & KV-usage thresholds & post-overload backlog \\
Basin~\cite{basin} & parked; shed under sustained overload & predictor; profiled capacity & post-overload backlog \\
Parking, clients leave after~$\theta$ & parked, lost after $\theta$ & $\theta$ & backlog returns as $\theta$ grows \\
\textbf{SALT} & rejected at the first request & constants, fixed once & rejects new sessions \\
\bottomrule
\end{tabular}
\end{table}

\textbf{Request-level rejection.}
\label{sec:motivation:turns}
Rejecting turns breaks sessions, because most turns belong to sessions already in progress. If each turn is rejected
independently with the same probability, the share of rejections that hit continuing sessions equals the
share of continuation turns, $1 - 1/\mathbb{E}[K]$ for $K$ turns per session, about 88\% for Synth.
In our runs, 77--84\% of the rejected turns belonged to sessions that had already been served.

\textbf{Session-level parking.}
Session-level caps prevent the collapse, but the sessions they park form a backlog that outlives the overload
(\S\ref{sec:analysis}).
We look for a rule that bounds this after-effect without a tuning step.

\section{Analysis of Session Admission}
\label{sec:analysis}

A session window must do something with the sessions it cannot admit.
We compare \emph{parking}, the choice of CONCUR~\cite{concur} and Basin~\cite{basin}, with \emph{fail-fast}, the
choice of SALT, in the classic contrast between a delay system and a loss system.
The model explains why the two differ in how long the effects of an overload last, and \S\ref{sec:eval:park} checks it in
simulation and on the GPU. The model leaves out the cache, which the window of \S\ref{sec:design} protects.

\subsection{System Model and Goals}
\label{sec:analysis:model}

\textbf{Model.}
Sessions arrive as a Poisson process whose rate is $\lambda_{hi}$ during an overload of length $T_p$ and
$\lambda_{lo}$ afterwards. The system starts empty.
An admitted session occupies one of $W$ slots from admission until its last turn completes, for a lifetime $S$ drawn
i.i.d.\ from a distribution $G$ with mean $1/\mu$ and squared coefficient of variation $c^2$, and $\bar G = 1 - G$.
A session that arrives while all $W$ slots are busy waits in a FIFO queue under \emph{parking} and is rejected on
arrival under \emph{fail-fast}, which makes the window a loss system~\cite{kelly1979}. Under either rule, no turn of an
admitted session is ever rejected.
Parked sessions wait as long as it takes and rejected sessions do not return. Corollary~\ref{cor:patience} relaxes
both.

\textbf{Assumptions.}
Lifetimes are independent of admission decisions. On the GPU they are longer while the engine is saturated, so we read
$\mu$ as the measured per-slot release rate of the phase under discussion.
Admission is class-blind: the gateway does not see a session's future lifetime or footprint.

\textbf{Goals.}
We ask four things of an admission rule for interactive sessions.
\emph{Bounded after-effect.} After the overload, admission and first-token latency return to their no-overload levels
within a time that does not grow with the length of the overload.
\emph{Immediate decision.} A session learns immediately whether it is admitted and never queues at the gateway.
\emph{No throughput loss.} At saturation, the rule admits sessions as fast as any rule with $W$ slots.
\emph{Few rejections.} The rule turns away as few sessions as possible.
Parking meets the last two goals but not the first two (Theorem~\ref{thm:dichotomy}(a)). Fail-fast meets the first
three goals (Theorem~\ref{thm:dichotomy}(b), Proposition~\ref{prop:greedy}) and, among rules that decide on arrival,
rejects the fewest sessions (Proposition~\ref{prop:greedy}).

\subsection{Parking versus Fail-Fast}
\label{sec:analysis:parking}

\begin{figure}[t]
\centering
\includegraphics[width=\columnwidth]{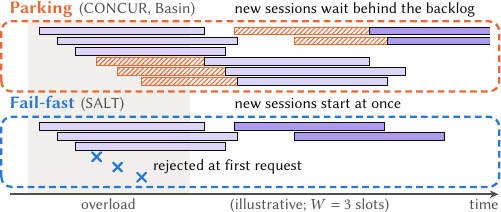}
\Description{Two timelines of the same arrivals with a window of three slots: under parking, excess sessions wait at the gateway and later sessions wait behind them; under fail-fast, excess sessions are rejected and later sessions start at once.}
\caption{Sessions that arrive after the overload start at once under fail-fast but wait behind the backlog under parking
(illustrative; same arrivals in both rows; darker bars: arrivals after the overload; hatched: waiting at the gateway).}
\label{fig:parkreject}
\end{figure}

A parked session uses no GPU memory, but it delays the sessions that arrive after it.
Each second of overload adds to the parked backlog, while fail-fast leaves only the remaining lifetimes of the sessions
admitted during it. Figure~\ref{fig:parkreject} applies both rules to the same arrivals.

\begin{theorem}[After-effect of an overload]
\label{thm:dichotomy}
\textbf{(a) Parking.} If excess sessions are parked, the expected backlog $\tau$ seconds after the overload satisfies
\[
  \mathbb{E}\,Q(T_p + \tau) \;\ge\; (\lambda_{hi} - W\mu)\,T_p \;-\; (W\mu - \lambda_{lo})\,\tau \;-\; W(1 + c^2).
\]
Hence the expected backlog grows at least linearly with the length of the overload, and it stays positive for at least
$[(\lambda_{hi} - W\mu)\,T_p - W(1 + c^2)]/(W\mu - \lambda_{lo})$ seconds after the overload.

\textbf{(b) Fail-fast.} If excess sessions are rejected on arrival, no session ever waits, and a session arriving
$\tau$ seconds after the overload is rejected with probability at most
$\Pr\big(N_{old}(\tau) + \Pi(\tau) \ge W\big)$, where $N_{old}(\tau)$ counts the sessions admitted before the overload ended
that are still active, and $\Pi(\tau)$ is an independent Poisson variable with mean $\lambda_{lo}\int_0^\tau \bar G(u)\,du$.
This bound depends on the overload only through the remaining lifetimes of at most $W$ sessions, whatever its length
$T_p$.
\end{theorem}

\begin{proof}[Proof sketch]
(a)~Idle periods only delay departures, so by Lorden's bound~\cite{lorden1970} at most $W(\mu t + c^2)$ sessions leave
by time $t$ in expectation, and the backlog is at least the arrivals minus these departures minus $W$.
(b)~An infinite-server system that starts from the sessions active at $T_p$ and sees the same arrivals and lifetimes
always contains the loss system, so a rejection requires $W$ sessions in it. By the marking theorem, its later arrivals
still active are Poisson, and marking the overload's arrivals the same way gives
$\mathbb{E}\,N_{old}(\tau) \le \min\{W,\ \lambda_{hi}\int_\tau^\infty \bar G(u)\,du\}$ for any $T_p$.
\end{proof}

\noindent Sessions still active when a long overload ends tend to be long ones (the inspection paradox, which returns
in \S\ref{sec:design:budget}), so on average they need $(1 + c^2)/(2\mu)$ more seconds to finish. This sets how long
fail-fast's after-effect lasts.

At our operating point the constant $W(1+c^2)$ in (a) is as large as the backlog itself, so (a) gives the
\emph{scaling} of the effect and the fluid limit gives its \emph{size}: a backlog $q_0$ left at the end of the overload
drains in
\begin{equation}
  t_d \;\approx\; \frac{q_0}{W\mu - \lambda_{lo}} \;=\; \frac{q_0}{W\mu\,(1-\rho_W)}, \qquad
  \rho_W = \frac{\lambda_{lo}}{W\mu},
  \label{eq:drain}
\end{equation}
which diverges as $\lambda_{lo}$ approaches $W\mu$.
Basin's fluid model gives the same drain time for the queue of sessions waiting to enter (its Eq.~4)~\cite{basin}.
Theorem~\ref{thm:dichotomy} adds the fail-fast branch, which leaves no backlog to drain.

\subsection{Fail-Fast Optimality and Client Patience}
\label{sec:analysis:greedy}

\begin{proposition}[Optimality of fail-fast]
\label{prop:greedy}
Among admission policies that decide on arrival, do not observe a session's lifetime or footprint, and keep at most
$W$ sessions active, fail-fast, which admits whenever a slot is free, admits stochastically at least as many sessions as any other
policy by every time $t$.
No policy that keeps at most $W$ sessions active and does not observe lifetimes, whether or not it lets sessions wait,
admits more than $W\mu$ sessions per second in the long run.
\end{proposition}

\begin{proof}[Proof sketch]
Give the $k$-th session admitted by either policy the same lifetime. By induction on $k$, fail-fast admits its $k$-th
session no later, and the throughput bound follows as in Theorem~\ref{thm:dichotomy}(a).
\end{proof}

\noindent Letting sessions wait therefore adds no throughput at saturation.
During our GPU overloads, fail-fast admitted sessions within 3\% of the bound $W\mu$.

\begin{corollary}[Client patience and retries]
\label{cor:patience}
\textbf{(i)} If parked sessions leave after waiting $\theta$, the queue holds only sessions that arrived within the last
$\theta$ seconds, and in the fluid model the longest wait after an overload is $\min\{\theta, w_\infty\}$, where
$w_\infty$ is the longest wait under infinite patience.
\textbf{(ii)} Under fail-fast, a retry is just another arrival at the gateway: it never puts more than $W$ sessions in
the engine and costs no GPU work.
\end{corollary}

Parking and fail-fast are thus the two ends of a range indexed by the patience $\theta$.
A gateway that parks leaves $\theta$ to the client, and production clients are patient: the OpenAI and Anthropic Python
SDKs time out after 600\,s by default~\cite{openai-sdk,anthropic-sdk}, the order of the longest waits in our parking runs
(557--807\,s).
A gateway that rejects sets $\theta = 0$ itself. Clients that keep retrying rebuild a queue on their side, and (i)
applies with $\theta$ equal to their retry budget.

\begin{takeaway}
Admit or reject each new session at its first request instead of leaving its wait to the client's patience, and
never reject a turn of an admitted session.
\end{takeaway}

\section{SALT Design}
\label{sec:design}

\subsection{Overview}
\label{sec:design:overview}

\begin{figure}[t]
\centering
\includegraphics[width=\columnwidth]{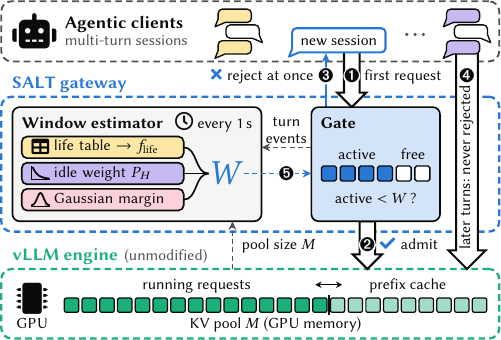}
\Description{Block diagram in three layers. Top: agentic clients whose multi-turn sessions are drawn as chat bubbles; the first request of a new session goes down to the gate. Middle: the SALT gateway, in which a window estimator combines a life table, the idle weight P_H and a Gaussian margin into the window W and sends it to the gate; the gate admits the session to vLLM while fewer than W of its slots are active and rejects it at once otherwise; later turns of admitted sessions bypass the gate. Bottom: the unmodified vLLM engine on a GPU, whose KV pool of size M holds the KV of running requests and the prefix cache; the engine reports M to the estimator, and the gate reports turn events.}
\caption{SALT's gate admits or rejects each new session at its first request without holding it, and its window estimator
recomputes $W$ every second (block arrows: requests; dashed arrows: signals).}
\label{fig:overview}
\end{figure}

Figure~\ref{fig:overview} shows SALT's two parts, a gate and a window estimator, in front of an unmodified vLLM
engine.
The \emph{gate} decides at a session's first request~(\stepno{1}). It admits the session if fewer than $W$ sessions
are active~(\stepno{2}) and rejects it otherwise~(\stepno{3}), and later turns of admitted sessions pass through
untouched~(\stepno{4}).
The \emph{window estimator} recomputes $W$ every second~(\stepno{5}) from the size $M$ of the engine's KV pool and
from a life table of footprints and session ends per turn index.
Because footprints grow with a session's age, the window budgets lifetime averages (\S\ref{sec:design:budget}).
It adds a Gaussian margin for fluctuations (\S\ref{sec:design:headroom}) and charges an idle context only for the next
$H$ seconds, since it may never return (\S\ref{sec:design:cache}).
Algorithms~\ref{alg:gate} and~\ref{alg:window} list the logic, except an emergency brake (\S\ref{sec:design:params}).

\subsection{Session-Boundary Admission}
\label{sec:design:admit}

The gate applies fail-fast admission (\S\ref{sec:analysis:parking}) once per session, in lines~2--3 of
Algorithm~\ref{alg:gate}.
In a deployment, a rejection is an immediate HTTP~429, and a \texttt{Retry-After} hint or \texttt{x-should-retry:
false} tells the client whether to come back.
By Proposition~\ref{prop:greedy}, fail-fast rejects the fewest sessions among rules that never
make a session wait. By Corollary~\ref{cor:patience}, retries cannot push the engine past $W$ sessions.

\subsection{Lifetime-Average Footprint}
\label{sec:design:budget}

The window must reserve memory for sessions whose footprint keeps changing.
A session's KV footprint grows with every turn, because each turn's context contains all previous turns, and the
footprint SALT charges drops while the session is idle and its context may be evicted (\S\ref{sec:design:cache}).

\begin{proposition}[Lifetime-average budget]
\label{prop:lifetime}
Let $F(a)$ be a session's KV footprint at age $a$ and $S$ its lifetime.
Under any admission policy that does not look at $(S, F)$, the long-run average footprint per active session is
\begin{equation}
  f_{\mathrm{life}} \;=\; \frac{\mathbb{E}\!\left[\int_0^S F(a)\,da\right]}{\mathbb{E}[S]} .
  \label{eq:flife}
\end{equation}
In a stationary system this equals the current mean footprint of the active sessions.
When many slots fill at once, as after a cold start, the active sessions are young. If footprints grow with age, their
current mean underestimates $f_{\mathrm{life}}$, and for footprints that grow linearly from $f_0$, this mean tends to
$f_0$ right after the cold start.
\end{proposition}

\begin{proof}[Proof sketch]
For i.i.d.\ sessions independent of admission, Little's law for time averages~\cite{heyman1980} gives the time-average
total footprint and number of active sessions as the admission rate times $\mathbb{E}\int_0^S F(a)\,da$ and
$\mathbb{E}[S]$. Their ratio, a renewal-reward average~\cite{asmussen2003}, is $f_{\mathrm{life}}$.
At time $t$ after a cold start with Poisson arrivals and no binding window, the ages of the active sessions are i.i.d.\ with density
proportional to $\bar G(a)$ on $[0, t)$, so for $F(a) = f_0 + \beta a$ their mean footprint tends to $f_0$ as $t \to 0$,
whereas $f_{\mathrm{life}} = f_0 + \beta(1 + c^2)/(2\mu)$.
\end{proof}

\noindent Because admission is irreversible, a slot must be budgeted for its session's average over its whole lifetime
rather than for its current footprint.
The cold-start bias is the inspection paradox of \S\ref{sec:analysis:parking} seen from the other side, and
\S\ref{sec:eval:ablation} measures it on the GPU.

SALT estimates $f_{\mathrm{life}}$ online with a \emph{life table} indexed by turn number: the gate records when
sessions continue or end (Algorithm~\ref{alg:gate}, lines~5 and~9), and the estimator accumulates footprints
(Algorithm~\ref{alg:window}, lines~1--3) and evaluates the table (lines~6--7).
For turn index $k$ it records how often sessions end after turn $k$ ($h_k$), how long the stay at index $k$ lasts
($d_k$), and the time-averaged footprint during that stay ($\bar\varphi_k$).
\begin{algorithm}[t]
\caption{SALT admission gate}
\label{alg:gate}
\begin{algorithmic}[1]
\Require window $W$ (Algorithm~\ref{alg:window})
\AlgState admitted sessions $\mathcal{A}$; life table $L$; for each $i \in \mathcal{A}$, its turn index $k_i$,
  context $c_i$ and idle age $g_i$
\Ensure admission or rejection of each new session
\Procedure{OnFirstRequest}{$s$} \Comment{new session $s$}
  \State \textbf{if} $|\mathcal{A}| < W$ \textbf{then} $\mathcal{A} \gets \mathcal{A}\cup\{s\}$, $k_s \gets 0$, forward
  \State \textbf{else} reject $s$ at once \Comment{fail-fast (Thm.~\ref{thm:dichotomy})}
\EndProcedure
\Procedure{OnRequest}{$i, k$} \Comment{turn $k \ge 1$, never rejected}
  \State record continuation in $L$; $k_i \gets k$; mark $i$ running; forward
\EndProcedure
\Procedure{OnResponseEnd}{$i$}
  \State mark $i$ idle; $c_i \gets$ its context length
\EndProcedure
\Procedure{OnSessionEnd}{$i$}
  \State record in $L$ that $i$ ended after turn $k_i$; $\mathcal{A} \gets \mathcal{A}\setminus\{i\}$
\EndProcedure
\end{algorithmic}
\end{algorithm}%
\begin{algorithm}[t]
\caption{SALT window estimator, run every $\Delta = 1$\,s}
\label{alg:window}
\begin{algorithmic}[1]
\Require KV pool $M$; $z$, $H$, $n_0$; mean turn increment $\hat u$; the state of Algorithm~\ref{alg:gate}
\Ensure window $W$
\For{each $i \in \mathcal{A}$}
  \State $\varphi_i \gets$ reserved KV, or $P_H(g_i)\,(c_i + \hat u)$ if idle \Comment{Prop.~\ref{prop:ttl}}
  \State add $\varphi_i\Delta$ and $\Delta$ to row $k_i$ of $L$
\EndFor
\State $m, v \gets$ smoothed mean and coefficient of variation of the $\varphi_i$
\If{at least $n_0$ sessions have ended}
  \State from $L$: $h_k$, $d_k$ and $\bar\varphi_k$ of each turn index $k$
  \State $f \gets \hat f_{\mathrm{life}}$ from Eq.~\eqref{eq:lifetable} \Comment{Prop.~\ref{prop:lifetime}}
\Else
  \State $f \gets m$ \Comment{snapshot until the table matures}
\EndIf
\State $W \gets \max\{N : N f + z\, v f \sqrt{N} \le M\}$ \Comment{Prop.~\ref{prop:window}}
\end{algorithmic}
\end{algorithm}%
With survival probabilities $r_0 = 1$ and $r_{k+1} = r_k (1 - h_k)$, the estimate is
\begin{equation}
  \hat f_{\mathrm{life}} \;=\; \frac{\sum_k r_k\, d_k\, \bar\varphi_k}{\sum_k r_k\, d_k},
  \label{eq:lifetable}
\end{equation}
the plug-in form of Eq.~\eqref{eq:flife} decomposed by turn.
Sparse rows are shrunk toward pooled values, and indices beyond the largest one observed get a geometric tail that
grows the footprint by the mean per-turn increment.
Until it has seen $n_0 = 5$ session ends, SALT sizes the window from the smoothed current mean footprint (Algorithm~\ref{alg:window}, line~9).
This snapshot underestimates footprints after a cold start (Proposition~\ref{prop:lifetime}), which a cold system
absorbs because it is far from full.
A young table errs the other way, because the first sessions to end are short ones. Its overestimate shrinks within
five minutes but makes SALT conservative in the first minutes after a cold start.

\subsection{Gaussian Margin}
\label{sec:design:headroom}

Budgeting every slot at its mean would overflow the KV pool about half the time, because the total footprint
fluctuates around $N f_{\mathrm{life}}$.

\begin{proposition}[Equivalent-capacity window]
\label{prop:window}
If the footprints of $N$ active sessions are independent with mean $f_{\mathrm{life}}$ and standard deviation
$\sigma$, then under the normal approximation the largest $N$ with
\begin{equation}
  N f_{\mathrm{life}} + z_{1-\varepsilon}\,\sigma\sqrt{N} \;\le\; M
  \label{eq:window}
\end{equation}
keeps the probability that the footprints exceed the KV pool $M$ at about $\varepsilon$.
A Bernstein margin~\cite{boucheron2013} bounds this probability by $\varepsilon$ for any independent, bounded
footprints, at the cost of a smaller window.
\end{proposition}

\begin{proof}[Proof sketch]
The rule applies the central limit theorem to the total footprint of $N$ stationary sessions, of mean
$N f_{\mathrm{life}}$ and standard deviation $\sigma\sqrt{N}$.
Applied to the centered footprints, Bernstein's inequality~\cite[Cor.~2.11]{boucheron2013} replaces the Gaussian margin
with a wider one that is valid at every finite $N$ and grows with the largest footprint.
\end{proof}

SALT sets $W$ to the largest $N$ that satisfies Eq.~\eqref{eq:window} (Algorithm~\ref{alg:window}, line~10), with $\varepsilon = 0.1$
($z = 1.28$).
It takes $\sigma$ as $f_{\mathrm{life}}$ times the coefficient of variation of the current footprints.
Eq.~\eqref{eq:window} is the Gaussian equivalent-capacity rule of bufferless call
admission~\cite{hui1988,guerin1991,kelly1996}.
Unlike a call's rate, which is stationary from setup on, a session's footprint grows with its age, so the mean in
Eq.~\eqref{eq:window} must be the lifetime average of Proposition~\ref{prop:lifetime}.
An overflow also evicts prefixes and slows the engine (\S\ref{sec:motivation}) instead of dropping packets.
Over a run, the margin made the window 13\nobreakdash--14\% smaller than $M/\hat f_{\mathrm{life}}$ on Synth and 17--20\% with
doubled contexts or on the 14B model, and \S\ref{sec:eval:ablation} ablates it.

\subsection{Prefix-Cache Protection}
\label{sec:design:cache}

Charging an idle session its whole context would reserve room for it indefinitely and shrink the window, even if the
session will not return soon.
SALT instead counts an idle context of age $g$ with weight
$P_H(g) = \Pr(Z \le g + H \mid Z > g)$, the probability that the session returns within the next $H$ seconds, where
$Z$ is the idle gap between turns (Algorithm~\ref{alg:window}, line~2).

\begin{proposition}[TTL budget]
\label{prop:ttl}
\textbf{(a)} For any distribution of idle gaps, the $P_H$ weighting charges an idle context, on average, what a TTL
cache with timeout $H$ would hold for it: $\mathbb{E}\int_0^Z P_H(g)\,dg = \mathbb{E}[\min(Z, H)]$.
\textbf{(b)} Let $T_C(t)$ be the \emph{characteristic time} of an LRU cache~\cite{che2002,fricker2012}: the idle age
of the oldest context still cached at $t$.
$T_C$ falls below $H$ exactly when the TTL occupancy $O_H$, the running KV plus all contexts released in the last
$H$ seconds (including those of ended sessions), exceeds $M$.
Hence, if $O_H \le M$ with probability at least $1 - \varepsilon$ at the instants turns return, the hit ratio of
returning turns is at least $F_Z(H) - \varepsilon$.
\end{proposition}

\begin{proof}[Proof sketch]
(a)~By Tonelli's theorem, both sides equal the integral over $g \ge 0$ of $\Pr(g < Z \le g + H)$.
(b)~A full LRU cache evicts released contexts in the order of their release, so a context is cached exactly when its
idle age is below $T_C$; the occupancy is non-decreasing in the age threshold, so $T_C < H$ exactly when $O_H > M$.
A returning turn hits if and only if its gap is below $T_C$, hence with probability at least
$\Pr(Z \le H,\ T_C \ge H) \ge F_Z(H) - \varepsilon$.
\end{proof}

\noindent SALT thus charges each session what a TTL cache with timeout $H$ would hold for it, so contexts returning
within $H$ seconds stay cached unless the pool overflows.
Part (a) is a statement about the mean, and $O_H$ also counts the contexts of sessions that ended in the last $H$
seconds (about 5\% of $M$), which SALT does not charge. We therefore treat $\varepsilon$ as a nominal level and check
the margin on the GPU (\S\ref{sec:eval:window}).

\subsection{Implementation and Overhead}
\label{sec:design:params}

\begin{table}[t]
\centering
\caption{SALT's constants (fixed on Synth before the first GPU~run).}
\label{tab:params}
\small
\setlength{\tabcolsep}{4pt}
\begin{tabular}{@{}l>{\raggedright\arraybackslash}p{0.62\columnwidth}l@{}}
\toprule
Constant & Role & Value \\
\midrule
$\varepsilon$ & nominal overflow probability in Eq.~\eqref{eq:window} & 0.1 \\
$H$ & reuse horizon of the idle weighting & 15\,s \\
$n_0$ & ended sessions before the life table is used; shrinkage weight & 5 \\
period & update of $\hat f_{\mathrm{life}}$ and $W$ & 1\,s \\
$\tau_s$ & smoothing of $\hat u$ and of the footprint spread & 30\,s \\
warm-up & returns observed before $P_H$ is used & 40 \\
brake & hit ratio over 10\,s; requests awaiting a first token & 0.5; 8 \\
\bottomrule
\end{tabular}
\end{table}

SALT has no tuning step. We fixed every constant in Table~\ref{tab:params} in simulation on Synth
(\S\ref{sec:eval:setup}) before the first GPU run and kept it for all workloads and models, and nothing is profiled
offline.
\S\ref{sec:eval:ablation} varies $\varepsilon$, $H$, $n_0$ and the brake's queue threshold.

SALT needs five inputs.
Each request must carry a session identifier, as Continuum's requests carry a program identifier~\cite{continuum}.
Our load generator supplies it.
SALT sees the start and end of every turn as it forwards requests and streams responses. It charges a running turn
its prompt plus the larger of the tokens generated so far and the running mean output length.
It learns that a session has ended from an explicit signal, which our load generator sends. A
deployment can take this signal from the agent framework or fall back on an idle timeout, which in simulation works
at the cost of holding the slot until it expires.
It also needs the KV pool size $M$, which vLLM reports at startup, and, for its brake, the engine's hit ratio.
$P_H$ comes from a Kaplan--Meier estimate of the return gaps. Until 40 returns have been observed, idle contexts
count in full.
In our prototype the gate runs in the load generator's process, in front of its HTTP client.
An admission decision is one comparison, and the once-per-second update of the life table and the window takes about
60\,$\mu$s for 40 active sessions.
An emergency brake shrinks the window for 30\,s if the engine's hit ratio over 10\,s falls below 0.5 while more than
8 requests await a first token.
It pauses admitted sessions at turn boundaries, the one case in which SALT delays an admitted session. It never
triggered in our GPU runs.

\section{Evaluation}
\label{sec:eval}

\begin{figure*}[t]
\centering
\includegraphics[width=\textwidth]{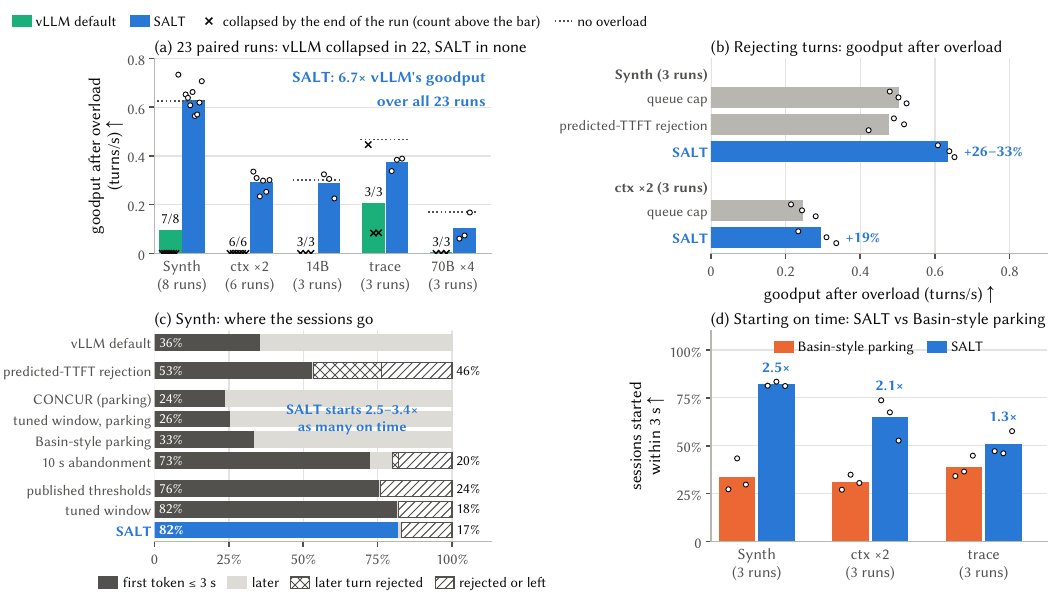}
\Description{Left: bars of goodput after the overload for vLLM's default scheduler and SALT in five settings, with one marker per run, crosses for collapsed runs and the number of collapsed runs above each vLLM bar. Right: one stacked bar per method showing which share of Synth's sessions got a first token within 3 seconds, later, had a later turn rejected, or were rejected at the first request.}
\caption{Main results: vLLM's default scheduler collapsed in 22 of the 23 paired overload runs and SALT in none (a).
SALT's goodput after the overload was 19--33\% higher than with request-level rejection (b), and SALT started
2.5--3.4$\times$ as many Synth sessions within 3\,s as parking (c) and 1.3--2.5$\times$ as many as Basin-style parking on
all three workloads (d). (a)~Every paired run (settings in Table~\ref{tab:settings}); (b--d)~three seeds per workload;
$\uparrow$: higher is better.}
\label{fig:main}
\end{figure*}

Our evaluation answers five research questions:
\begin{itemize}
  \item \textbf{RQ1:} How does SALT perform compared with the baselines under overload (\S\ref{sec:eval:collapse})?
  \item \textbf{RQ2:} How does SALT affect the latency of new sessions (\S\ref{sec:eval:park})?
  \item \textbf{RQ3:} How robust is SALT across workloads, models and hardware (\S\ref{sec:eval:window})?
  \item \textbf{RQ4:} How much does each component of SALT contribute to its performance (\S\ref{sec:eval:ablation})?
  \item \textbf{RQ5:} How accurately does our simulator predict the GPU runs (\S\ref{sec:eval:sim})?
\end{itemize}

\subsection{Experimental Setup}
\label{sec:eval:setup}

\begin{table}[t]
\centering
\caption{GPU settings: workload, model, KV pool (tokens), arrival rate during and after the overload (sessions/s), and
seeds (in parentheses: SALT and the tuned window only).}
\label{tab:settings}
\footnotesize
\setlength{\tabcolsep}{1.5pt}
\begin{tabular}{@{}llllll@{}}
\toprule
Setting & Workload & Model, GPUs & KV pool & Rates & Seeds \\
\midrule
Synth & Synth & Llama 8B, A800 & 461,792 & 0.16, 0.06 & 2, 4, 6, 11--15 \\
ctx\,$\times$2 & Synth, contexts $\times$2 & Llama 8B, A800 & 461,792 & 0.09, 0.03 & 2, 4, 6, 11--13 \\
14B & Synth & Qwen 14B, A800 & 238,336 & 0.09, 0.03 & 2, 4, 6 \\
trace & Copilot trace & Llama 8B, A800 & 461,792 & 0.075, 0.03 & 2, 4, 6 (8, 10, 12) \\
70B\,$\times$4 & Synth & Llama 70B, 4 A100 & 497,072 & 0.09, 0.04 & 2, 4, 6 \\
\bottomrule
\end{tabular}
\end{table}

\textbf{Testbed.}
One NVIDIA A800 80GB PCIe GPU runs vLLM 0.31.0 with prefix caching and its default scheduler.
Inference services at HPC centers run on the same class of GPU, for example
vLLM on the DGX A100 nodes of ALCF~\cite{first}.
Table~\ref{tab:settings} lists the models and their KV pools. We extend the context of Qwen2.5-14B-Instruct to 64K
tokens with YaRN.
A second testbed, a node with four A100-SXM4-80GB GPUs (the A800 is the A100's export variant) connected over PCIe,
runs Llama-3.1-70B-Instruct with tensor parallelism, and prefill runs at about 1,750 tokens per second there.
The gateways and the load generator run on the same host and talk to vLLM's OpenAI-compatible API.
We also use a simulator, an iteration-level model of one vLLM-like engine whose KV pool is shared by running requests
and an LRU prefix cache. Its iteration times are fitted to microbenchmarks on each testbed, and the GPU gateway runs
the simulator's SALT code, frozen before the first GPU run.

\textbf{Workloads.}
Synth is a synthetic agent workload. Its sessions arrive as a Poisson process, start with a log-normal context (median 4,096
tokens), add a tool result and an output on every turn, and pause between turns for a short (tool) or a long (user)
think time. A session draws its number of turns with mean 10 and ends earlier once its context exceeds 32K tokens.
The doubled-context variant scales every input length and the context limit by two.
The trace workload replays GitHub Copilot agent sessions from the public 2026 traces~\cite{ghcp}: a uniform sample
of 10,459 sessions from one day, each with its recorded calls, prompt and output lengths, and the measured gaps
between calls. A session makes 27 calls on average (median 14) and lasts 52 minutes (median 6.5).
In the replay, sessions arrive as a Poisson process at our rates, and contexts grow monotonically, without prompt
edits or prompts shared across sessions. Because the median production prompt has 56K tokens, we scale all input
lengths by 0.25 to fit the 8B model on one GPU. Output lengths and the gaps keep their recorded values.

\textbf{Protocol.}
Each run starts from an empty system, overloads it for 15 minutes and then runs 30 minutes at a lower rate. We chose
both rates with the simulator (\S\ref{sec:eval:sim}) so that the lower one alone is sustainable.
Table~\ref{tab:settings} lists both rates of each setting, and we chose those of the four-GPU node before its first run.
Within a 45-minute run, the low rate alone did not collapse vLLM's default scheduler in at least ten simulated seeds of
each setting. Nor did it collapse vLLM in the six GPU runs without an overload (three on Synth and one each on the
14B model, the trace and the four-GPU node).
Every configuration uses the same seeds, so all methods see the same sessions.
Seeds 2, 4 and 6 are those on which the simulator predicted a collapse of the default scheduler when we planned
the first GPU runs, and we compare all methods on them.
SALT, the tuned window and the default scheduler also ran on the other seeds in Table~\ref{tab:settings}, which were
not selected, and the published thresholds also ran on those of Synth.
A rejected session does not retry unless stated otherwise.

\textbf{Baselines.}
All baselines are our own gateway-side implementations. Besides vLLM's default and two request-level baselines, we
compare session caps in two ways. An ablation of the admission rule keeps one window and changes only what happens to
excess sessions, and a comparison of windows keeps fail-fast admission and changes only the window. CONCUR as designed
and Basin-style parking stand for the published parking controllers.
\emph{vLLM default} admits everything, and \emph{+ host KV tier} adds 56\,GiB of CPU memory through vLLM's native
offloading.
\emph{Predicted-TTFT rejection} (Mooncake-style) applies the TTFT test of Mooncake's admission check~\cite{mooncake} to every turn and
rejects a turn whose predicted TTFT exceeds the 3-s objective. We omit Mooncake's decoding checks, which target
disaggregated decode instances.
\emph{Queue cap}, our variant, adds to a CONCUR window a cap that rejects a turn when four turns already wait.
A turn rejected by either request-level baseline is not retried.
\emph{CONCUR}~\cite{concur} grows a window of active agents additively while KV usage is low and cuts it
multiplicatively when usage is high and the hit ratio has fallen (AIMD), and pauses admitted agents above the window at
turn boundaries.
We run it as designed, with new sessions parked, and with SALT's fail-fast admission, so that the comparison isolates
the window.
The fail-fast version runs once with the published thresholds, whose lower threshold ``requires more careful
calibration''~\cite{concur}, and once with thresholds we tuned on Synth by a search over 236 settings in the simulator,
the \emph{tuned window}.
Like SALT's constants, these thresholds were fixed on Synth before any GPU run, so every other workload is new to both.
\emph{Tuned window, parking} keeps that window but parks, and \emph{parking, 10\,s abandonment} lets parked clients leave
after 10\,s.
\emph{Basin-style parking} ports Basin's gateway~\cite{basin}: new sessions wait in one queue in arrival order, as in
Basin's hardware prototype, and are admitted while the peak contexts of the admitted sessions fit a budget that adapts
to the hit ratio. We give the port these peak contexts exactly.
A parked session is shed only under sustained overload, once the head of the queue has waited 15 minutes.
Our port omits decode-memory lending and the ordering of engine queues by session priority, which need Basin's
modified,~disaggregated~engine.

\textbf{Metrics.}
\emph{Goodput} counts the turns per second whose TTFT is at most 3\,s and whose time per output token is at most
100\,ms, after the overload unless stated otherwise. A rejected turn counts as a failure.
A session starts \emph{on time} if its first request gets a first token within 3\,s, including any gateway wait, and a
rejected session never does.
\emph{Post-overload success} is the share of the sessions arriving in the 20 minutes after the overload that start
within 10\,s and see no rejection.
We fixed goodput after the overload, the share of sessions with a rejected turn and the first-request TTFT before the
runs, and defined the on-time and post-overload-success views and goodput during the overload and over the whole run
after seeing the data.
Basin charges a gateway wait to a session-level slowdown~\cite{basin}. We charge it to the first request's TTFT.
``$A$ is $x$\% higher than $B$'' means $A = (1 + x/100)\,B$. Intervals are 95\% confidence intervals of paired
differences over the~seeds.

\subsection{RQ1: Overall Performance}
\label{sec:eval:collapse}

\textbf{SALT prevents the collapse in every run.}
Across the 23 paired overload runs on Synth, doubled contexts, Qwen2.5-14B, the trace and the four-GPU node, SALT never
collapsed, but vLLM's default scheduler collapsed in 22 (Figure~\ref{fig:main}a).
A run counts as collapsed if the engine is still stuck in its last 10 minutes, so one trace run had a high goodput
after the overload and collapsed only near its end. On the eight
fresh seeds, which were not selected, the default collapsed in seven.
No controller with a session window collapsed in any run.
SALT completed 6.7$\times$ as many turns within the latency objectives as the default after the overload, and
2.7$\times$ as many over the whole runs.
In the one paired run in which the default recovered on its own, SALT's goodput stayed within 3.6\% of it.
Neither a 56\,GiB host-memory KV tier nor a limit of 32 running requests, which bounds requests rather than sessions,
prevented the collapse on any of the three GPU seeds.
Nor did a warm start of 15 minutes at the low rate.

\textbf{Rejecting turns breaks sessions.}
On Synth, request-level rejection also avoided a lasting collapse, but at the sessions' expense: predicted-TTFT rejection
rejected a turn in 46\% of the sessions, half of them after the session had started (Figure~\ref{fig:main}c).
It also let goodput fall below 0.1 turns per second for 7--11 of the first 25 minutes of each run, which never happened
with SALT.
SALT's goodput after the overload was 33\% higher than that of predicted-TTFT rejection (42\% over the whole run;
Figure~\ref{fig:main}b).
Against the queue cap, which rejected a turn in 45\% of the sessions, it was 26\% higher on Synth and 19\% higher with
doubled contexts.

\subsection{RQ2: Latency Analysis}
\label{sec:eval:park}

\begin{figure}[t]
\centering
\includegraphics[width=\columnwidth]{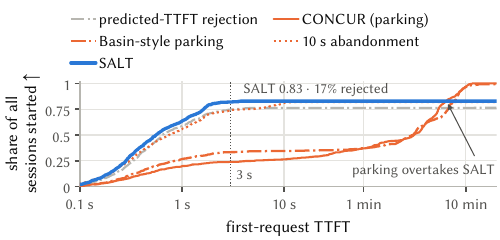}
\Description{Share of all Synth sessions started against first-request latency on a logarithmic axis, for predicted-TTFT rejection, two parking controllers, parking with 10-second abandonment, and SALT.}
\caption{SALT starts 82\% of Synth's sessions within 3\,s, against at most a third under parking, which overtakes SALT only
after 6.5--7.6 minutes (A800; three seeds).}
\label{fig:firsttoken}
\end{figure}

\textbf{On Synth, SALT starts 2.5--3.4$\times$ as many sessions on time as parking.}
Figure~\ref{fig:main}c follows every session of Synth on the three seeds where we compare all methods, and counts
rejected sessions as failures.
The tuned window with fail-fast admission, the same window with parking, and parking with 10-s abandonment form an
ablation of the admission rule. They share the window, the seeds and the engine, and only what happens to excess
sessions differs.
CONCUR, the tuned window with parking and Basin-style parking park without a timeout. They rejected no session, yet
they started only 24--33\% of all sessions on time, against 82\% for SALT, which rejected 17\%.
Under parking, the median first request waited 3 minutes.
Figure~\ref{fig:firsttoken} plots the share of all sessions that had started against the wait for a first token.
A rejected session never starts, so SALT's curve levels off at 0.83, the share it admits, and parking overtook SALT only for users who
would wait more than six minutes.
The gap was widest after the overload, when the backlog delayed new sessions: post-overload success was 0.96
under SALT, against 0--0.04 under parking.
Basin-style shedding never triggered, because no parked session waited the full 15 minutes.

With doubled contexts and on the trace, SALT started 2.1$\times$ and 1.3$\times$ as many sessions on time as
Basin-style parking (Figure~\ref{fig:main}d).
After minutes of waiting, parking eventually serves the sessions that SALT rejects, which raised its goodput after the
overload on all three workloads (by 9--16\% on Synth).

\begin{figure}[t]
\centering
\includegraphics[width=\columnwidth]{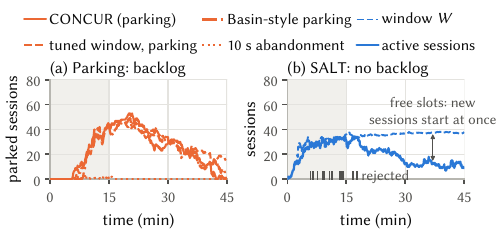}
\Description{Left: sessions parked at the gateway over time under four parking controllers. Right: SALT's window, its active sessions and the times of its rejections.}
\caption{SALT holds no backlog and stops rejecting within 3 minutes of the overload's end, while parking carries the
overload into the rest of the run (Synth, one run, A800; ticks: arrivals SALT rejected).}
\label{fig:gate}
\end{figure}

\begin{figure}[t]
\centering
\includegraphics[width=\columnwidth]{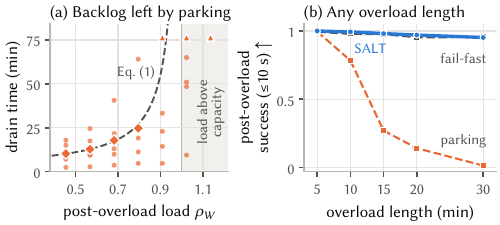}
\Description{Left: drain time of the parked backlog against the post-overload load, with the fluid model's curve. Right: share of post-overload sessions that start within 10 seconds against the overload's length, for parking, fail-fast and SALT.}
\caption{Only parking's after-effect grows with the overload (simulation). (a)~$W = 32$, 15-minute overload, five seeds;
diamonds: means; triangles: not drained; Eq.~\eqref{eq:drain} with a fitted $W\mu = 0.088$\,s$^{-1}$. (b)~Synth, eight seeds.}
\label{fig:drain}
\end{figure}

\textbf{Only parking leaves the backlog of Eq.~\eqref{eq:drain}.}
At the end of the overload, the nine parking runs held 35--67 parked sessions (Figure~\ref{fig:gate}a), which took
18 to more than 30 minutes to drain, consistent with the form of Eq.~\eqref{eq:drain} at each run's backlog and
release rate.
In simulation, Eq.~\eqref{eq:drain} with one fitted release rate matched the mean drain time within 1--8\% for
$\rho_W \le 0.8$ (Figure~\ref{fig:drain}a).
As the overload grew from 5 to 30 minutes, post-overload success under parking fell from 1.00 to 0.01
(Figure~\ref{fig:drain}b).
Fail-fast kept it at 0.95--1.00 by rejecting more sessions as the overload grew, up to 24\%.
SALT and the tuned window stopped rejecting within 212\,s of the overload's end on all eight Synth seeds
(Figure~\ref{fig:gate}b shows one of them).
At every such rejection, sessions admitted during the overload still held at least 21 slots.

\begin{figure}[t]
\centering
\includegraphics[width=\columnwidth]{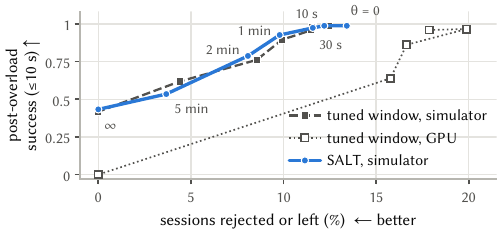}
\Description{Post-overload success against the share of sessions rejected or left, one marker per bound on the gateway wait, from zero (fail-fast) to unbounded (parking); simulation lines for SALT and the tuned window and GPU points for the tuned window.}
\caption{Waiting a few seconds at the gateway behaves like failing fast, and longer waits reject fewer sessions only by
letting the backlog return (labels: bound $\theta$; simulator: Synth, 20 seeds; GPU: three seeds).}
\label{fig:theta}
\end{figure}

\textbf{Short waits behave like fail-fast.}
When parked clients left after 10\,s, no backlog remained, and post-overload success was 0.97, close to SALT's 0.96.
Of all sessions, 20\% left, against the 17\% that SALT rejected.
Figure~\ref{fig:theta} varies the bound $\theta$ on a new session's wait, from fail-fast ($\theta = 0$) to parking.
Longer bounds reject fewer sessions, but on the GPU a 120-s bound let post-overload success fall to 0.64.
The GPU runs use the three seeds on which the simulator predicted a collapse, so they lie below the simulator's
20-seed average.
Rejected retries never reach the engine, so clients that keep retrying wait on their own side without slowing
admitted sessions, and no run collapsed.

\subsection{RQ3: Robustness Analysis}
\label{sec:eval:window}

\begin{figure}[t]
\centering
\includegraphics[width=\columnwidth]{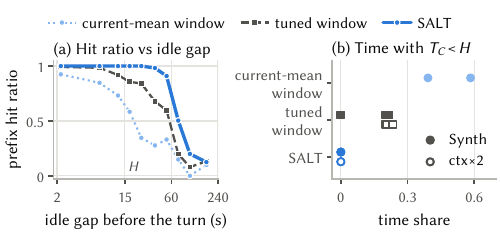}
\Description{Left: prefix hit ratio of returning turns against their idle gap for three windows. Right: share of time in which the cache's characteristic time is below H, one marker per run.}
\caption{SALT kept the cache's characteristic time $T_C$ above $H = 15$\,s, so returning turns hit the cache until idle
gaps far beyond $H$ (A800; last ten minutes of the overload; (a)~Synth, three seeds, two for the current-mean window of \S\ref{sec:eval:ablation};
(b)~one marker per run).}
\label{fig:ttl}
\end{figure}

\textbf{Without a tuning step, SALT matches a window tuned on Synth.}
Over the eight Synth seeds, SALT's goodput after the overload was 9\% higher than with CONCUR's published thresholds.
It was on par with the tuned window ($+0.3\%$, interval $-2.7$ to $+3.3\%$), and both matched the runs without an
overload, in which demand rather than the window limits goodput.
On these eight seeds, both rejected 14\% of the sessions.
During the overload, when capacity binds, SALT served 7.7\% more (interval $+0.8$ to $+14.7\%$), because it kept the
cache (Proposition~\ref{prop:ttl}).
Its characteristic time $T_C$, the idle age of the oldest context still cached, never fell below $H$ in the last ten
minutes of the overload, so its hit ratio stayed near one until idle gaps far beyond $H$ and then
stepped down (Figure~\ref{fig:ttl}a).
Reconstructed from the turn logs, the TTL occupancy $O_H$ of Proposition~\ref{prop:ttl} exceeded $M$ during at most 1\%
of any GPU overload under SALT.
The reconstructed $T_C$ predicted whether a returning turn hits for 96--100\% of turns across all controllers and both
workloads.
The tuned window's characteristic time was below $H$ for 20--22\% of the time on two of three seeds
(Figure~\ref{fig:ttl}b).

\textbf{With doubled contexts, SALT's goodput is 10\% higher.}
Its window shrank to less than half its size on Synth without retuning, while the tuned
window kept 18--23 sessions and thrashed (Figure~\ref{fig:ttl}b).
SALT's goodput was higher on all six seeds, by 10\% overall (interval $+3$ to $+17\%$).

\textbf{The window carries over to larger models.}
On Qwen2.5-14B the two windows were on par (0.285 against 0.281).
With the 70B model on four GPUs, SALT's goodput after the overload was higher on all three seeds, by 53\% overall
(interval $-39$ to $+146\%$).
During the overload it was 83\% higher ($+33$ to $+133\%$), and SALT rejected fewer sessions.
In simulation SALT stayed within 2\% of the tuned window on twelve held-out variants of Synth, whose windows ranged from
19 to 76 sessions under the same constants.
Because the tuned window is also flat around its tuned point in simulation, SALT's advantage is that it reaches this
goodput without a tuning step.

On the trace, neither window let the engine collapse, whereas the default scheduler collapsed on all three paired
seeds. A quarter of the trace's sessions outlive a 45-minute run, so SALT budgets each slot for a lifetime the run
never reaches, and its margin grows with the spread of the footprints. This conservative budget left SALT's goodput
after the overload 16\% and 35\% lower than the tuned window's on the two sets of three trace seeds
(\S\ref{sec:eval:setup}).

\subsection{RQ4: Ablation Study}
\label{sec:eval:ablation}

\begin{figure}[t]
\centering
\includegraphics[width=\columnwidth]{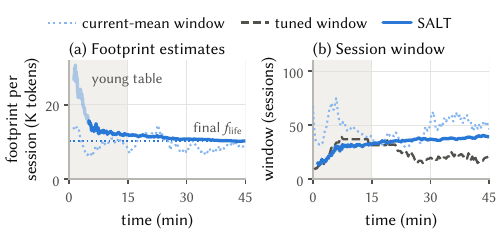}
\Description{Left: per-session footprint over time from the current active set and from SALT's life table. Right: windows of SALT, of the tuned window and of the current-mean window over time.}
\caption{Early in the overload, a window sized from the current mean footprint is about twice SALT's, because the young
sessions of a cold start look small (Synth, one run, A800; the current-mean window has no margin).}
\label{fig:window}
\end{figure}

\begin{table}[t]
\centering
\caption{Ablation of SALT's window in simulation: goodput after the overload, SALT's in turns/s and each variant's
change (bold: 5\% or more; Synth: 8 seeds; doubled contexts: 6; no run collapsed).}
\label{tab:ablation}
\footnotesize
\begin{tabular}{@{}lcc@{}}
\toprule
Variant & Synth & Contexts $\times$2 \\
\midrule
SALT (turns/s) & 0.620 & 0.282 \\
no idle weighting ($P_H \equiv 1$) & \boldmath$-6\%$ & \boldmath$-10\%$ \\
no margin ($z = 0$) & $+1\%$ & \boldmath$-7\%$ \\
life table used at once & $+1\%$ & $0\%$ \\
current-mean window + margin & $-1\%$ & \boldmath$-15\%$ \\
\bottomrule
\end{tabular}
\end{table}

\textbf{Idle weighting and lifetime averages matter most.}
On the GPU, a window sized from the current mean footprint without a margin, the current-mean window, was about twice
SALT's early in the overload (Figure~\ref{fig:window}).
Its extra sessions grew their contexts after admission, and the cache thrashed about one lifetime later
(Figure~\ref{fig:ttl}b).
Its goodput after the overload was 10\% lower than SALT's (6\% lower even with SALT's margin, against 1\% in
simulation, Table~\ref{tab:ablation}).
In simulation (Table~\ref{tab:ablation}), idle weighting paid off on both workloads, and the margin and the lifetime
averages paid off once contexts doubled, where dropping the margin also let 2 of 6 runs thrash (none with it).
No single change of $\varepsilon$, $H$, $n_0$ or the brake's queue threshold moved goodput by more than 1.5\% on Synth or
7.3\% with doubled contexts.

\subsection{RQ5: Simulator Validation}
\label{sec:eval:sim}

\begin{figure}[h]
\centering
\includegraphics[width=\columnwidth]{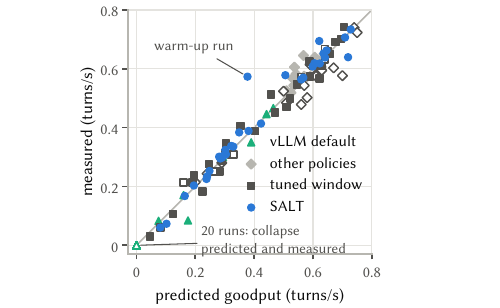}
\Description{Predicted against measured goodput after the overload, one marker per GPU run predicted before it started, for SALT, the tuned window and vLLM's default scheduler, with the diagonal of perfect prediction.}
\caption{Under the final calibration, all 100 outcomes registered before the GPU runs were predicted right, and SALT's
goodput was off by 0.023 turns/s on average over 32 runs (both testbeds; filled: final calibration; hollow: original).}
\label{fig:prereg}
\end{figure}

Before each GPU run, we registered the simulator's prediction of its outcome, collapse or recovery, and of its
goodput. In Figure~\ref{fig:prereg}, each marker is one such run, and a collapse sits at the origin.
Under its final calibration, the simulator predicted all 100 registered outcomes.
Its prediction of SALT's goodput after the overload had a mean absolute error of 0.023 turns per second over 32 GPU
runs.
We chose that calibration, a factor of 1.2 on all iteration times, after the first GPU outcomes, and the ten earliest
runs preceded the registry.

\section{Related Work}
\label{sec:related}

\textbf{Metastability and admission control.}
Metastable failures persist after their trigger is removed~\cite{bronson2021}, because a sustaining effect keeps them
alive~\cite{huang2022}. Here an overload is the trigger, and the sustaining effect is the eviction of cached prefixes by
running requests, as in the bistability of telephone networks~\cite{gibbens1990} and thrashing in virtual
memory~\cite{denning1968}.
Rejecting new sessions to protect admitted ones is an old principle in web servers~\cite{cherkasova2002}.
Breakwater admits RPCs with credits, lets a client without a credit queue its requests until a deadline derived from
the latency objective, and tells the client immediately when it drops a request~\cite{breakwater}. The objective thus
bounds the wait, as in Corollary~\ref{cor:patience}.
DAGOR admits by user rather than by session, because a rejected user who logs in again starts a new
session~\cite{dagor}. Under SALT, a re-created session is simply a new arrival.
LLM sessions share a cached context across turns, which makes the session the unit of cost.
SALT's window applies the Gaussian equivalent-capacity rule of call admission~\cite{hui1988,guerin1991,kelly1996} to
sessions whose footprint grows with age, hence the renewal-reward average of Proposition~\ref{prop:lifetime}. The
optimality of fail-fast (Proposition~\ref{prop:greedy}) parallels results on trunk reservation in loss
systems~\cite{miller1969,key1990}.

\textbf{LLM serving and KV caching.}
vLLM pages KV memory and caches prefixes~\cite{vllm}, and SGLang shares them in a radix tree~\cite{sglang}.
Sarathi-Serve~\cite{sarathi}, DistServe~\cite{distserve} and Llumnix~\cite{llumnix} schedule requests for latency
objectives and VTC for fairness~\cite{vtc}. CachedAttention keeps the KV caches of multi-turn conversations in a memory
hierarchy~\cite{cachedattention}, and Preble routes prompts across replicas for prefix reuse~\cite{preble}.
Continuum pins the KV cache of a request that ends in a tool call for a time-to-live chosen per tool~\cite{continuum}.
SALT uses a time-to-live only to size its window, so the two are complementary and we do not evaluate Continuum.
Mooncake rejects a request before its prefill when its predicted latency would miss the objective~\cite{mooncake}.
SALT moves this decision to the session boundary, before a session's context is cached.
OpenTela~\cite{opentela}, FIRST~\cite{first} and SAIA~\cite{saia} run inference services on the GPU nodes of
supercomputing centers. In the HPC community, recent systems switch parallelism under non-stationary
traffic~\cite{flyingserving} or offload memory under latency objectives~\cite{novaserve}, and LLM-Pilot characterizes
and optimizes inference services~\cite{llmpilot}.
SALT decides which sessions one engine of such a service admits and leaves the engine unchanged.

\textbf{Session-level control of agentic workloads.}
Basin~\cite{basin}, developed concurrently with SALT, reports a similar collapse on prefill--decode disaggregated
SGLang and derives the drain time of the queue of sessions waiting to enter. It parks new sessions when its budget on
predicted peak contexts fills, as in branch~(a) of Theorem~\ref{thm:dichotomy}, and sheds them only under sustained
overload. Unlike Basin, SALT rejects the transient excess at the first request, sizes its window from lifetime averages
without offline profiling or a trained predictor, and leaves a colocated engine unmodified.
CONCUR applies AIMD congestion control to the number of active agents in offline batch inference and reports a related
loss of cache hits mid-batch~\cite{concur}. Once tuned, its window matches SALT on our synthetic workload, but its
published thresholds yield less goodput and its parking leaves a backlog.
ThunderAgent pauses whole agent programs when their contexts, with those waiting for a tool discounted, exceed the KV
pool~\cite{thunderagent}. MISA-T caps the new sessions of RL rollouts and holds the requests beyond the
cap~\cite{misat}, and MARS decouples admission from execution for agents that load GPUs and CPUs~\cite{mars}.
These systems target batch inference, rollouts or autonomous agents, react to the current occupancy and can pause
admitted work. SALT instead targets interactive sessions, sizes its window from lifetime averages and never holds a new
session.
In simulation, a port of ThunderAgent behaves like a milder form of parking: it serves every session but starts only 64\% of those
arriving after the overload within 10\,s.
Metronome bounds the KV cache of real-time interaction models~\cite{metronome}, while SALT bounds how many sessions
share it.

\section{Discussion}
\label{sec:discussion}

\textbf{Bounding the wait.}
Rejecting and parking are the two ends of the bound $\theta$ on a new session's wait (Corollary~\ref{cor:patience}).
Services that promise a first token within seconds should keep $\theta$ near zero, as SALT does, because waits of a few
seconds already behave like failing fast (Figure~\ref{fig:theta}).

\textbf{Beyond one engine.}
SALT needs only the engine's KV pool size and hit ratio and each session's identifier and end signal
(\S\ref{sec:design:params}), so it should carry over to other engines with a prefix cache, such as SGLang, on which
Basin reports a similar collapse~\cite{basin}.
In a cluster of the kind HPC centers run~\cite{opentela,first}, a session rejected by one node can go to another
immediately.
Coordinating admission across nodes, so that a rejected session goes straight to a node with a free slot, is a
natural extension.

\textbf{Extensions.}
SALT's window is an open-loop budget for transient overloads, the regime in which parking's backlog does its damage.
In day-long simulations of the trace, in which sessions finish within the run, it matched the tuned window at rates the KV pool sustains. Overloads that
persist above those rates call for a window that also reacts to the measured cache state, as CONCUR's does, and
closing this loop is the natural next step.
Admission by session class, such as by the first prompt's length, is a multi-class stochastic
knapsack~\cite{ross1989}, where reservation policies could give each class its own service level.

\section{Conclusion}
\label{sec:conclusion}

Prefix caching couples running requests with the cache that keeps them cheap, so a 15-minute overload can leave vLLM
collapsed long after the load subsides.
Capping the active sessions prevents the collapse. Parking the sessions that the cap cannot admit leaves a backlog
after the overload, while rejecting them at their first request leaves none.
SALT admits or rejects each session once, at its first request, and sizes its window from lifetime-average footprints.
In 23 overload runs on one A800 GPU and a four-GPU A100 node, SALT never collapsed, but vLLM's default scheduler
collapsed in 22.
On our synthetic workload, SALT started 82\% of all sessions within 3\,s and parking at most a third, even though SALT
rejected 17\%.
Without a tuning step, SALT matched CONCUR's window tuned on that workload, and its goodput was 10\% higher when
contexts doubled.
For HPC centers that serve interactive inference beside their batch workloads, failing fast at the session boundary
bounds the after-effect of an overload on new sessions, whatever the overload's length.

\bibliographystyle{ACM-Reference-Format}
\bibliography{refs}

\end{document}